# What You Don’t Expect When You’re Expecting: Privacy Analysis of Femtech

Jacob Erickson, Jewel Y. Yuzon and Tamara Bonaci

***Abstract* - In this paper, we focus on *femtech*, a category of software, diagnostics, and products that serve female health needs. While acknowledging the unprecedented growth and potential of the femtech industry, we recognize the importance, the sensitivity and the ease of access to the data recorded and shared by femtech apps. We examine the range of threats arising from the misuse and abuse of femtech apps. We then conduct a two-pronged analysis of a selection of femtech apps. First, we analyze privacy policies of these apps, to identify which data those apps self-report to share, and with whom. Next, we perform network analysis, to identify what data the apps actually share with third parties, and how that data is pre-processed and transmitted to the third parties. The goals of our paper are: (i) to point out the severe consequences of possible misuse of femtech, and (ii) to examine appropriate technical and regulatory approaches to improve the current industry, without trying to slow it down.**

## I. Introduction

**Female technology** or **femtech** is a category of software, diagnostics, and products that serve female health needs. The most widely used services include fertility advising, period-tracking, pregnancy and nursing care, women’s sexual wellness, and reproductive system health care [36, 41, 69].

In 2018, femtech companies raised $392 million in funding, and some estimates project that femtech will be a $50 billion industry by 2025 [41, 69]. Although femtech can range anywhere from high-tech underwear to at-home monitoring devices, emerging femtech is more widely used in the form of mobile applications. These applications enable users to easily track reproductive wellness and fertility by providing details about their health.

Investors and venture capitalists, on one hand, and medical practitioners, gender and sexuality researchers, on the other, agree that femtech has large potential, and unprecedented opportunity to provide services with tangible benefits. Women make up to 80% of the household healthcare-related spending decisions, and the “main areas of concern for women are centered on access to affordable healthcare, maternal and childcare, family planning and fertility, mental health, management of chronic diseases and elderly care. Most femtech applications therefore revolve around key women’s health issues, such as reproductive and maternal health, general health, and wellness, which includes mental health, chronic diseases, and communicable diseases” [69]. Many recent studies, such as [25, 27, 43, 50], focusing on the performance of femtech seem to confirm its benefits.

The use of femtech apps, however, often come at a privacy cost. These privacy costs may be sufficiently high that they negate, and outweight many of the benefits of femtech. Almost all femtech developers collect and use highly personal and sensitive user data, beyond the expected functionalities of the apps themselves. Almost always, the collected data is shared with third party data aggregators for targeted advertising, and frequently the data itself is not adequately protected (or not protected at all) while being transferred to data aggregators.

Sharing of user data with data aggregators is not a new, or a simple problem to tackle. When it comes to femtech data, however, the problem is more pronounced due to the sensitive nature of the data. In their 2016 paper [31], Gurevich et al., introduced the concept of **inverse privacy**, and stated that “an item of personal information is inversely private if some party has access to it, but you don’t”. We claim that much of the highly personal data collected by femtech apps is inversely private. In the efforts to track their reproductive health, for example, the users are often compelled to provide information about their mental health. A user might not see any cause for concern in providing this information in a journal-like entry to an app, but from a privacy perspective,

J. Erickson is with the Khoury College of Computer Sciences, Northeastern University, Seattle, WA, 98109 (e-mail: erickson.jac@northeastern.edu).

J. Y. Yuzon is with the Khoury College of Computer Sciences, Northeastern University, Seattle, WA, 98109 (e-mail: yuzon.j@northeastern.edu).

T. Bonaci is with the Khoury College of Computer Sciences, Northeastern University, Seattle, WA, 98109 (e-mail: t.bonaci@northeastern.edu). Dr. Bonaci is the corresponding author.

and especially over a longer period of use, it clearly becomes inversely private.

The possible negative consequences of collection and sharing of femtech data are even more pronounced from the perspective of **unraveling privacy.** The unraveling of privacy is a concept introduced by Peppet in 2011 [57]. It hypothesizes that an attempt to signal some favorable information about ourselves through voluntary disclosure may eventually lead to the complete unravelling of privacy for all other individuals because the voluntary disclosures of one group puts pressure on other more vulnerable groups to also disclose information, whether that information is favorable for them or not.

Looking at an endorsement for one of the femtech apps provided by a senior director of a major company, one can observe the potential for unraveling privacy in action: “Our maternity costs were high, and we needed a more effective solution. Ovia Health helped us reduce costs by improving health outcomes in a way that was both high-tech and respectful of our employees’ privacy. Since we launched, we’ve increased the number of employees engaging with not just Ovia Health, but all of our family benefits” [10]. While the employees of this particular company have voluntarily chosen to use Ovia Health, the pressure for vulnerable employees to provide potentially intrusive health information expands as other employees do the same.

In this paper we therefore focus on the possible privacy impact of femtech. We specifically focus on femtech apps, and we investigate the possible negative implications of the collection and sharing of femtech data with third party data aggregators. In doing so, we focus on the following guiding questions:

(1) Which data are femtech apps collecting about their users?
(2) Which data are the apps disclosing to be shared with data aggregators?
(3) Which data aggregators are the apps disclosing that they share data with?
(4) Which third parties are the data actually shared with?
(5) How are the data being transferred to the third parties?

Our contributions can be listed as follows:

1. We perform a comprehensive study to identify and analyze the most popular femtech apps across both major mobile phone platforms.

2. We analyze the privacy policies of the selected groups of femtech apps to identify the reported third party partners, and the reported data shared with those partners.

3. We additionally perform a longitudinal analysis of the selected apps’ privacy policies, to observe any major changes in those policies, in light of recently enacted major legal privacy frameworks, as well as recently publicized issues with data collection.

4. We perform a network analysis to track which data, and how and with whom do the selected apps share.

The rest of this paper is organized as follows: in Section II, we analyze which data users are typically expected to input into femtech apps, and we identify various ways in which such data can be misused and abused. In Section III, we provide an overview of related and background work. In Section IV, we present the experimental setup used to perform network analysis. In Section V, we present observations from the performed network analysis, as well as our findings related to the longitudinal audit of femtech apps’ privacy policies. In Section VI, we discuss some of the limitations of our study. In Section VII, we summarize our results, and attempt to put them in a broader context, listing possible next steps for all the involved stakeholders. Section VIII concludes the paper.

# II. The Rise and Reign of Femtech

## 2.1 What is femtech?

Femtech is a category of software, diagnostics, and products that allow women to monitor their health and wellness. The most widely used services include fertility advising, period-tracking, pregnancy and nursing care, sexual wellness, and reproductive system health care [69].

Many femtech services are available as phone apps, and the majority of such apps are free in the Google Play [58] or the Apple App Store [67], (although several apps also offer paid premium editions). Currently, some of the most popular apps are menstruation and pregnancy tracking apps, such as Clue [4], Flo [5], and Maya [7].

To use a femtech app, users are typically expected to input information regarding their sexual and medical history. While some apps have a simple interface that includes only a calendar to input period start and end dates, most apps also ask questions about a user’s weight, age, mood, exercise regimen, smoking and cancer history, as well as a myriad of health, activity and habits information.

Many apps, such as Flo [5], also support a notion of community, and provide a forum where users can discuss their health concerns and wellness with others. Other apps, such as Maya [7], also send user notifications, regarding ovulation, or late periods. Additionally, users may choose to receive daily tips for improving sexual health and wellness.

## 2.2 Why is Femtech Important?

Many studies point to how the health and wellness needs of the female population have historically been underserved, see for example [32,49,53,66,70]. This has particularly been the case when it comes to reproductive health, many aspects of which have historically been taboo (and in some parts of the world still are) [32].

Recent studies, such as [69], indicate that women around the world are the primary healthcare decision makers for their families in 90% of cases, and that women account for 80% of healthcare professionals [69]. Taking these statistics into account, it is important to acknowledge that femtech applications provide a space for women to address their personal wellness with applications that are specifically catered to their needs, and that provide tangible benefits.

It is therefore no surprise that femtech is a fast-rising industry with promising projections of being a $50 billion industry by 2025 [41, 69]. Figure 1 represents an info-graphic, reproduced from TechCrunch, and it illustrates the reported trends.

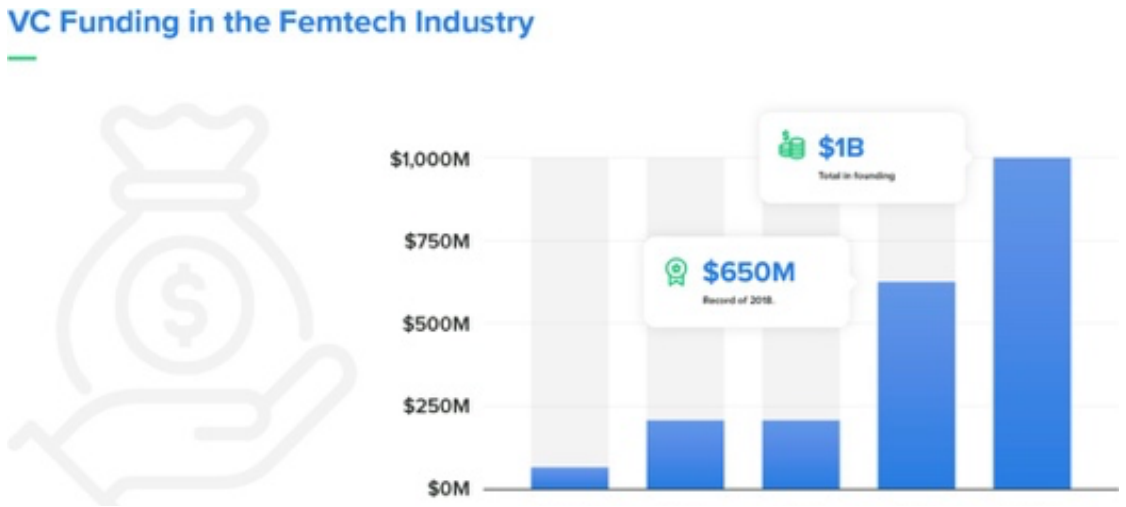

*Figure 1: Info graphics by TechCrunch, presenting recent and projected investments into the femtech industry. It is estimated that femtech will be a $50 billion industry by 2025.*

## 2.3. Femtech and Data Aggregators

While the development of femtech may itself be seen as a positive given its emphasis on the underserved area of female health (as discussed in section 2.2), the general business model of femtech, and the connection to data aggregators present considerable risks that may outweigh the potential benefits in practice. Even though most femtech apps are free in the app stores, with the treasure trove of accumulated user data, referred to as **femtech data**, developers frequently generate profit through **targeted advertising**, primarily by providing third party data aggregators access to the collected data.

Data aggregators collect and store numerous data points about individuals, ranging from general and public information, all the way to sensitive individual-specific information. These third parties collect and process (mine) information about users to establish:

(a) a representative profile of some population, based on the aggregated information of other available customers **(focus on a group),** and

(b) a specific consumer profile, tied to a consumer’s unique customer identifier **(focus on an individual).**

## 2.4. The Risk of Femtech

Monetization through targeted advertising is not a novel concept, or a novel problem with mobile apps, see for example [38, 72]. Most mobile apps (and all of the femtech apps in our analysis) openly disclose within their privacy policies that the information they collect will be shared with third party data aggregators. Moreover, privacy policies of many apps provide high-level information on the data they collect, and the third parties they transact with. The onus, however, is placed on the user to read through the privacy policies, and understand how their data is being handled.

Despite all of the publicized risks of targeted advertising, and the information available in privacy policies, the majority of users are still unlikely to be aware of which data about them are being collected, who that data is being shared with, and how the data are being used. This fact becomes particularly troubling in light of the private and highly sensitive nature of femtech data.

Unfortunately, due to the unregulated nature of how femtech data is shared with third parties, for how long, and for what purpose, the risk of femtech data (mis)use goes well beyond targeted advertising. We recognize six broad categories of the possible (mis)use of femtech data, ranging from morally questionable but legal use, to currently unused and unregulated use, all the way to illegal use of femtech data:

2.4 Use of femtech data for targeted advertising

2.4.1. Use of femtech data in a workplace

2.4.2. Use of femtech data in health insurance pricing

2.4.3. Use of femtech data in abusive relationships

2.4.4. Use of femtech data by attackers, for monetary gain and/or ransom

2.4.5. Use of femtech apps to spread health misinformation

### ***2.4.1*** *Use of Femtech Data in a Workplace*

The scope of possible uses of femtech in the workplace is illustrated well with the Ovia endorsement referenced in section I [10]. While the need to control business-related costs is a legitimate need, femtech data may provide a convenient, and easy-to-conceal method for discriminating against existing, as well as potential employees based on their reproductive health needs, for example. We can envision a scenario where a possible employer, with access to femtech data for a potential employee takes a pass on that employee, because they are, for example, going through fertility treatment.

While most labor-related regulation generally treats pregnancy as a protected characteristic, and therefore generally prohibits discrimination based upon pregnancy (see, for example [20]) at this point, access and use of femtech data when making employment-related decisions is generally unregulated.

### ***2.4.2*** *Use of Femtech Data in Health Insurance Pricing*

Health insurance discrimination on the basis of health status is a rather complex topic, as highlighted by the wealth of research publications on the subject, for example [21, 42, 65]. With the trends for personalized medicine, personalized health insurance, and monetary incentivization of healthy habits and fitness (see, for example the Virgin Pulse program [61]), this issue is likely to become even more complex. One can imagine a perfect unravelling of privacy, for example, where a health insurer, seeking to minimize its initial costs, incentivizes a small group of users to start providing access to their femtech data. The impact of this first phase is that in the second phase, effectively the whole population (or at least, the majority) are compelled to grant access to their femtech data to avoid a higher cost of insurance. In the last phase, however, inevitably the insurance costs for the whole population increases, based on the information extracted from the provided femtech data. Additionally, insurance-related costs can be further increased for identified subgroups based on the inferred behavior, and related costs for the members of such a subgroup. At this point, no regulation or legal framework seems to exist that would prevent such behavior.

#### **2.4.3** *Use of femtech data in abusive relationships:*

Use of technology in abusive relationships is an important topic, and in recent years, significant contributions have been made to shed light on this problem, as well as to mitigate and prevent it, see for example [17, 18, 28, 34]. While uncomfortable, it is possible to envision a scenario where femtech data, a tool meant to empower, is used to demean, hold in fear, or down-right hurt individuals caught in an abusive relationship of any sort.

#### **2.4.4** *Use of femtech data by attackers:*

Due to the way much of femtech data are currently being collected, stored and transferred to third parties, mounting an attack to get unauthorized access to such data is not a significant challenge. Moreover, if an attacker is determined to target a specific individual, as of right now, something like that seems feasible too. One can imagine scenarios where femtech data are used to blackmail individuals, embarrass them, or once again hurt them.

While it seems like a straight-forward decision to draw a line that designates any unauthorized use of femtech data (be it in abusive relationships, or by attackers) as illegal, as of right now, a framework regulating such illegal activities, and more importantly preventing them, does not seem to exist.

This concern is articulated in [64], where Rosas makes the case that the cybersecurity risks of femtech apps are similar to that of Yahoo!, Inc. when they faced several data breaches between the years of 2014 and 2016. Rosas states “The femtech industry faces impending data breaches similar to that of Yahoo’s. With the rise of femtech technology, comes an even greater risk of industry-wide privacy and data protection issues. Femtech companies adopt commercially reasonable standards when it comes to privacy and data security. But by current law, femtech mobile applications are left unregulated because the laws in place are constructed in such a way that femtech companies need not comply with any sort of security or data privacy requirements.”

#### **2.4.5** *Use of femtech to spread health misinformation:*

The risks we have highlighted thus far primarily focus on the misbehavior from external third parties. One other risk to consider involves users’ behavior directly. Femtech apps commonly include health-based discussion forums. While this feature can provide users with beneficial information and a sense of community, it is also possible that discussions will propagate misleading, erroneous, or even outright harmful misinformation. While this risk is always a possibility in any discussion-based forum, it is particularly acute when topics of health are considered.

## III. Background and Related Work

We present our overview of the relevant related work as two major groups: (a) related security and privacy issues of mobile phone apps, and (b) security and privacy of related health and life sciences technologies. Below, we present an overview of both categories.

### 3.1 Related Security and Privacy Issues of Mobile Phone Apps

Security and privacy of mobile apps has been a very active research area. One particularly active research question in this space has been the question of tracking the flow of data to and from a phone, and attributing it to a particular app. To address this problem, Enck et al., in 2010 introduced TaintDroid [24] which is a, “dynamic taint tracking and analysis system capable of simultaneously tracking multiple sources of sensitive data”. Since 2010, TaintDroid has been widely used, modified, upgraded and extended, see for example [14, 71, 76, 77].

Building on the existing results, in 2015., Xia et al., introduced AppAudit [75], a tool that combines static and dynamic analysis techniques in order to detect data leaks within apps in real time. Focusing specifically on location data, in 2016 Riederer et al., presented FindYou [62], a tool that attempts to perform a location data privacy audit, and package the results in more efficient and user-friendly ways.

Narrowing down to mobile health apps, in their 2018 paper [54], Papageorgiou et al., presented an in-depth security analysis of twenty Android mobile health (m-health) apps. The authors performed both static and dynamic analyses, as well as an audit of apps’ compliance with the existing regulatory frameworks. Their findings seem to indicate “that the majority of the analyzed applications do not follow well-known practices and guidelines, not even legal restrictions imposed by contemporary data protection regulation.”

## 3.2. Security and Privacy of related Health and Life Sciences Technologies

### ***3.2.1*** *Group Privacy, and the Strava App*

When thinking about recent security and privacy issues related to health technologies, the story of the Strava app [13] immediately comes to mind. In January 2018, Nathan Ruser showed how Strava’s heat maps can be used to reveal the locations of secret US military bases [2, 52]. This privacy breach happened because on-duty soldiers used the Strava app for fitness tracking while on a military base, and many of them used very similar, or the same, routes when exercising. Strava’s heat map publicly displayed the routes that its users took, and the more popular a route was, the deeper heat it had on the heat map.

Strava’s privacy breach was subsequently studied by Suh et al. [68] , Hassan et al. [33], and McKenna et al. [48] , among others. In [68], the authors introduced the concept of **group privacy**, showing how it is different from the concept of personal privacy, and how it impacts users’ perceptions of various information technologies.

Hassan et al. [33] extended the initial privacy concerns around activity apps such as Strava by showing that even when users of such apps are privacy-savvy and they choose to conceal their fitness activity near self-designated sensitive locations, an attacker can still infer users’ protected locations using the remaining available public information.

McKenna et al. [48] introduced the term **satellite + smart device information nexus**, and defined it as “across-device, across-platform, and multi-sourced data aggregation” that relies on satellite data. They went on to explain why privacy issues similar to those observed with the Strava app will likely become a frequent occurrence, and they point out that such privacy breaches may not be preventable by solely relying on technology. They propose that relevant legislative and regulatory changes will be necessary as well.

### ***3.2.2*** *Group Privacy and Genetic Toolkits*

In addition to “satellite and smart data,” another large technology category with severe potential impact on both personal and group privacy of their users are various genetic-based toolkits, such as Ancestry [3] and 23andMe [1].

An aspect of possible privacy implications related to the use of genetic technologies was publicly highlighted in 2018, with the “Golden State Killer” [59], the first criminal case where law enforcement relied on a public genetic database to identify a perpetrator. Research into possible security and privacy issues related to genetic toolkits predates, however, the “Golden State Killer” case.

In their 2015 paper [74], Wallace et al., discuss the privacy concerns of users self-reporting their ancestry and DNA data, and state that such data can be linked with other databases, and used by other third parties in ways that users do not, and cannot anticipate.

Similarly, in their 2015 paper [51], Naveed et al., present the current privacy challenges inherent to genetic information, and they provide medical and public policy context for such data. Coming at the issue from a different angle is paper [22], where Cristofaro et al. discuss encryption methods that companies could use to perform genetic relationship tests without risking user data.

In her 2017 paper, Drabiak [23] provides a deep-dive into the impact of big data on user genetic data, including the specifics of 23andMe’s business model, regulations, and privacy concerns, as well as third parties who may be able to access a user’s data.

Genetic databases and femtech applications each rely on users providing highly personal, sensitive, biometric data. Accordingly, the privacy concerns surrounding genetic databases, while not identical to those encountered in the femtech space are of a similar character. For instance, Wallace et al. [74] raise a concern that can be readily applied to femtech data: “The ease with which genealogical and other personal data from the client…can be shared, linked and used, raises issues of who gives consent to provide that data and how well all parties are aware of the implications of participation.” Similarly, femtech users may not be aware of which parties are using their data and how that data may be connected back to them in the future.

### ***3.2.3***. *Personal and Sensitive Information, and Dating Apps*

Another large group of apps that share similar information concerns to femtech apps are dating apps. In both cases, the metadata of how, when and for what purposes the apps are being used, as well as the data that users choose to disclose to those apps are personal and highly sensitive.

Over the last several years, the security and privacy of dating apps has been an active research area, and researchers have been focusing on various aspects of users’ privacy. In their 2015 paper [26], Farden et al., performed a forensic analysis on nine different dating apps to see what “artefacts” (such as cookies, pictures, etc.) are generated and stored by dating apps and on a user’s phone.

In their 2017 paper [19], Cobb et al., show how the information that users share on dating apps might make them identifiable by others outside of the app itself. Hoang et al. further extend that idea in their paper [35], and highlight the potential risks that dating app users my face, based on their publicly displayed location information (i.e., how close a user is to an “attacker”).

Further, in their 2017 paper [46], Lutz et al. highlight two possible kinds of privacy concerns likely to be experienced by Tinder and Grindr users. They refer to those privacy concerns as **institutional privacy**, defined as those concerns around what Tinder/Grindr will do with users’ data, and **social privacy** defined as concerns about what other users will do with users’ data.

In 2018 [15] Brandtzaeg et al., conducted network analyses of 21 free Android dating apps, and compared the observed network traffic with the stated dataflows from an app’s privacy policy. The authors observed that 19 dating apps shared users’ personal data with as many as 600 different first and third party domains, and that the majority of those domains were mostly located within the US.

## 3.3. Intimate Surveillance and Femtech Apps

In her 2014. paper [44], Karen Levy introduced the term **intimate surveillance**, and she organized the practice of intimate monitoring “...roughly along the “life course” of a relationship—from the search for an intimate partner via dating, to consensual sexual behavior, to questions of fertility, to issues dealing with abuse, violence, and revenge.”

Following Levy’s definition, femtech apps fit squarely into the category of intimate surveillance. Over the last several years, this new market category has been analyzed from different angles, and several authors have pointed out possible privacy issues with femtech [37, 45, 63, 64].

In their 2019 work, Privacy International, a UK-based charity focusing on privacy issues, published the first comprehensive analysis of privacy issues related to femtech apps [37]. The researchers provided a detailed description of their methodology, as well as of their results. They presented their findings, as well as the raw results. The authors performed an additional step of reaching out to the involved app developers and data aggregators, and they acknowledged where the developers had taken their findings into account and addressed the presented concerns. Lastly, they provided access to the received responses from data aggregators.

In this paper, we examine a similar space of femtech apps, and our methodology is similar to Privacy International’s approach. We additionally examine some of the apps not reported in [37]. Additionally, our last network analysis is performed after Privacy International’s publication. Unfortunately, even after Privacy International’s publication, our observed findings are in many aspects equally concerning, pointing to some of the same issues presented by Privacy International. This potentially indicates that there is a broader issue to address here, and we tackle that issue in Section 7.

# IV. Experimental Analysis of Privacy Implications of Femtech

## 4.1. femtech app selection process

The necessary step required to perform our planned experimental analysis was determining which femtech apps to analyze. To make that determination, we followed a few criteria, as outlined below.

We started out by searching the US-based Google Play [58] and Apple App [67] stores using keywords **“fertility”**, and **“period tracker”** to see which apps were top ranked, top downloaded, and/or came to the top of the results list.

Through this step, we collected a list of 20 femtech mobile applications. We next narrowed our set by focusing only on those apps that were available for both Android and iOS systems. From here, we decided to focus on fertility and menstrual health apps rather than pregnancy apps, so we filtered out the apps primarily focused on pregnancy. Finally, we filtered out the apps which had less than 50k user ratings between both the Google Play and the Apple App Store. This left us with a list of 10 apps. We subsequently added in the **Apple Cycle** tracker that is part of iOS 13 and Apple’s broader Health app. Despite its absence from the Google Play store, the Apple Cycle tracker is likely to be one of the most widely used apps available, given its default iPhone installation.

The final list of apps we further analyzed included:

1. Apple Cycle Tracking [73]
2. Clue [4]
3. Flo [5]
4. Glow [6]
5. Maya [7]
6. MIA Fem [8]
7. My Calendar [9]
8. Ovia [10]
9. Period Calendar [55]
10. Pinkbird [12]
11. Period tracker [11]

## 4.2 Privacy Policy Preprocessing

Each of the chosen femtech applications had a privacy policy available either within the application, or online. All privacy policies were downloaded as a .pdf, and will be made available within our repository, named with the date of download. Using pdfgrep [56], we searched for certain keywords in regard to the data transmission within the privacy policies. More specifically, we searched for the following keywords:

- third party/parties,
- data aggregator,
- partners,
- collaborators,
- HIPAA,
- encrypt, and
- share/sharing.

We additionally searched for the known names of data aggregators.

## 4.3 Network Analysis Preparation Step

The complete network analysis performed in this study was done using an iPhone 6S running iOS version 13.1.2. To view network traffic on the iPhone, we used Charles Proxy [60], a known man-in-the-middle HTTP proxy application that allows a user to see traffic going through a given network.

We set up Charles Proxy on a MacBook running macOS High Sierra Version 10.13.6, and used it on a home network. Next, we configured the experimental phone to allow its traffic to be viewed by manually setting the proxy on the phone’s WI-FI to the computer’s IP address and port number. The next step was to download the Charles Proxy root certificate onto the phone through the Charles Proxy website. Finally, we set SSL proxying settings within Charles Proxy to allow all hosts. This can be accomplished by navigating to the Proxy drop-down menu, and choosing “SSL Proxying Settings” which opens up a dialog box where users can specify the location of proxies to include.

When recording network traffic generated by an analyzed femtech app, no other apps were running on the phone, or on the computer, running Charles Proxy. Our raw experimental results are available in our repository.

# V. Results

## 5.1. Analysis of the femtech apps privacy policy

Focusing on our list of keywords to search for in femtech apps’ privacy policies, we observed the following general behavior:

- **Third party mentions:** within the privacy policies, we found that all the developers had mentions of third party or parties.

- **HIPAA mentions:** only two of the femtech apps mentioned HIPAA, in which these apps mentioned that they comply with the definition of **“protected health information”**, as outlined by HIPAA.

- **Encryption mentions:** only two apps had mentions of encryption, and discussed in part how their data were encrypted. However, when looking into the privacy policies of some of the other apps that did not mention encryption, they did include a brief section that security practices are in place to protect user information.

Figure 2 below represents raw keyword mention-counts across examined femtech mobile applications.

| Mobile Application | Keyword | | | | | | |
| --- | --- | --- | --- | --- | --- | --- | --- |
| | third party / parties | data aggregator | partner | collaborator | encrypt | share / sharing | HIPAA |
| Pinkbird | 2 | 0 | 0 | 0 | 0 | 3 | 0 |
| Glow | 18 | 0 | 8 | 0 | 0 | 27 | 4 |
| Ovia | 8 | 0 | 8 | 0 | 0 | 28 | 3 |
| Mia | 5 | 0 | 2 | 0 | 0 | 12 | 0 |
| Miaya | 11 | 0 | 3 | 0 | 0 | 6 | 0 |
| My Calendar | 9 | 0 | 5 | 0 | 0 | 2 | 0 |
| Period Tracker | 6 | 0 | 0 | 0 | 0 | 3 | 0 |
| Clue | 7 | 0 | 1 | 2 | 2 | 4 | 0 |
| Flo | 13 | 0 | 7 | 0 | 0 | 21 | 0 |
| Period Calendar | 1 | 0 | 0 | 0 | 0 | 0 | 0 |
| Apple | 11 | 0 | 2 | 0 | 2 | 11 | 0 |

Figure 2: Table representing raw keyword mention-counts across examined femtech mobile applications.

When analyzing the self-reported third parties, Facebook and Google Analytics were the most commonly mentioned as **parties the apps may share data with for promotional and marketing purposes**. AppsFlyer and Adjust, which were mentioned in a few privacy policies, are also data aggregators that submit information to Facebook, Apple Search Ads, and Google for targeted advertising.

Additional third parties mentioned are: AdColony, Matomy, MoPub Inc., One by AOL, Rubicon (specified within My Calendar’s privacy policy) along with Snapchat (mentioned in Flo’s Privacy Policy). Services are used for lookalike audiences and for the measurement and personalization of advertisements. Amazon was also mentioned within the My Calendar privacy policy, although its services were not specified.

Figure 3, included below after the bibliography, includes third parties that were mentioned at least one time, with the exception of Adjust, as data goes to a variety of third parties through their services.

Additionally, some of the apps discussed that they might import data from Google Fit if the user was using an Android device, and Apple HealthKit if the user was downloading the application with iOS. Users who chose to sign in with Facebook or other social media sites for some of the applications were also implicitly permitting the developers to access the information stored by these third party social media sites. Data pulled from these applications were not necessarily provided or sold to third parties. There were also mentions of apps utilizing Amazon Web Services (AWS) to specifically host their apps and backend services.

It is worth pointing out that within some of the privacy policies (e.g., Ovia, Maya), developers state that they will only **send cumulative or aggregate data to third parties (e.g., “30% of our users live east of the Mississippi”) for targeted advertising**.

## 5.2. Network analysis of femtech apps

Performing the analysis of privacy policies of femtech apps allowed us to cross-reference the chosen femtech apps’ privacy policies with the observed network traffic.

All privacy policies, Charles proxy files, app activity notes, and screenshots are provided in our repository for reference.

When reviewing the network traffic generated by the analyzed femtech apps, we observed a mixture of behaviors. The best protected apps showed very little, primarily showing the recipients of data, such as third party data aggregators, or the app provider’s own servers. In these cases, the data were encrypted, and we couldn’t see any of the specific data that were being sent over the network.

Conversely, the apps with the lowest protections were more troubling. Using Charles Proxy, we were able to see not only the data recipients, but in certain cases we could see unencrypted versions of network packets. This means that sensitive user information such as birth date, weight, menstrual cycle dates, personal notes, and symptoms associated with a woman’s cycle were easily viewable to us.[1] **Notably, this only applied to data that was being sent from an app to the app developer’s server, in each case, information going to data aggregators was encrypted *even when using Charles Proxy.***

As alluded to above, in the process of evaluating the apps, it became clear that certain apps were substantially worse for user privacy and protection than others. For the purposes of our paper, we will be calling the most concerning three of them x, y, and z. Each of these apps were worse than the others based primarily on the ease in which the network traffic sent between the app and the developer’s servers was decrypted. With a simple setup of Charles Proxy, we could see information that we directly entered into the apps when we were testing them. In app x, which has a community-based forum where users can discuss intimate details and ask questions, all the questions that we viewed, and their related user comments, were visible. This is undesirable since knowing the questions that a user viewed on the forum can reveal certain personal information. In the case of x, y, and z, the transmission of data from the developer’s servers to the phone was also viewable in certain cases. For example, we could view images from the application in Charles Proxy. In app y, Charles Proxy displays the full name provided by the user, plus their associated email and password used for signing up for the app.

For some apps, the data aggregators mentioned in the privacy policies were notably absent during our network analysis. For other servers, because the traffic is encrypted and the owner is unclear, we are not making claims that the server belongs to a data aggregator.

## VI. LIMITATIONS

We recognize the following four limitations to our study:

- Experimental analysis conducted with only one major mobile device operating system.
- Experimental analysis conducted with synthetic data generated by researchers
- Limitations to the longitudinal analysis of updates to the privacy policies of femtech apps
- Limitations to the possible analysis of data use once the data reaches data third party aggregators (and/or cloud computing platforms)

We next discuss the implications of each of these limitations.

### *6.1. Experimental analysis conducted with only one major mobile device operating system*

In our traffic analysis, we chose to focus on iOS, and we omitted an analysis with the Android-based mobile phone. In doing so, we focused on an operating system that is traditionally considered more privacy-conscious. We expect that our results with an Android-based mobile phone would reflect very similar patterns.

### *6.2. Experimental analysis conducted with synthetic data generated by researchers*

When analyzing network traffic generated by femtech apps, we relied on synthetic data, that we generated ourselves. In many cases, such data is exaggerated, unrealistic, or down-right impossible. Our decision to do so was deliberate; we aimed to analyze femtech apps without exposing any sensitive information about any member of our research team.

In many aspects, our analysis is not dissimilar to fuzz testing [30], in that we used invalid, unexpected, or random data as inputs to the tested femtech apps. It is, however, possible that our decision to use such synthetic data may have limited our findings. While unlikely, it is possible that we were not able to fully reach of all the apps’ features with our synthetic data, and that therefore we may have left some of the apps’ behaviors unexplored. Considering our results, especially those pertaining to the apps that verbatim transmitted user inputs to their own servers and data aggregators’ servers, we would like to think that, even if such limitations did occur, their impact on our analysis is negligible.

### *6.3. Limitations to the longitudinal analysis of updates to the privacy policies of femtech apps*

When analyzing femtech apps’ privacy policies, and their changes through time, we relied on the WaybackMachine [47]. Unfortunately, that meant that, in many cases, the snapshots of various femtech apps’ websites were taken asynchronously, and at various points in time.

[1] To be precise, the transmitted information was not necessarily sent in plain text, but rather, using a man-in-the-middle application such as Charles Proxy, we could view the data in plain text with relative ease.

To account for this limitation, we focused on each femtech application separately, and we only analyzed an evolution of its own privacy policy, as compared to its own previous versions. We recognize that making inferences about aggregated trends in the evolution of privacy policies of femtech apps is an interesting question on its own, especially in the light of recent relevant privacy frameworks, such as GDPR [29] and CCPA [16], but due to the limitations of our data sources, we refrain from making such inferences.

### *6.4. Limitations to the possible analysis of data use once the data reaches data aggregators (and/or cloud computing platforms)*

In several analyzed cases, the femtech apps communicated with the well-established cloud computing platforms, and in several cases, apps established several different connections simultaneously to the same cloud-computing platform. Most of such connections were encrypted.

Our educated guess is that many of the data aggregators are utilizing cloud computing platforms (as opposed to building their own infrastructures), and that the established connections were the instances of data transfer from an app to a data aggregator. In those cases where we were sure that was the case, we point it out in our findings. However, in many cases, establishing an entity behind the observed cloud computing resource has proven to be difficult.

In many aspects, the use of cloud computing platforms has made it harder to identify the actual recipient of data shared by the app. The impact of this is that we were not able to confirm that the data, in its raw form, is indeed shared with those partners listed in the apps privacy policy, and only with those partners.

## VII. Discussion

As indicated in studies that preceded our work [37, 63, 64], as well as in our experimental work, the majority of femtech apps in existence today are doing too little (or, in some cases, nothing at all) to protect highly-sensitive femtech data.

If femtech market projections are any indication, it is reasonable to expect that the availability and the use of femtech is only going to increase. Given the stated risks, leaving the current operating model of femtech apps as-is, and leaving the use of femtech data unregulated, seems, at best, reckless.

While the change cannot happen overnight, we identify four different groups of stakeholders, and call on each of them to do their part in protecting femtech users. The good news is that the femtech industry is still young, and open to (reasonable) changes, and that we, as a society, have a wealth of experience with use, misuse and abuse of personal information, which we can now draw from to prevent the same from happening with femtech data.

With that in mind, we make three specific categories of recommendations, given below.

### 7.1. Recommendations for Users

While hard, confusing and time-consuming, we recommend that users do their homework before downloading, and using femtech apps. As our experimental results indicate, not all apps are made equal, and not all of them treat user data the same way. While refraining from making any direct recommendations as to which apps to use, we hope that our work brings a user at least a step closer to being able to make an educated decision.

At the minimum, we would recommend femtech users investigate the following questions before downloading and using any (femtech) app:

> How transparent is an app regarding which data it collects, and how that data is used?
>
> Is an app asking for information that seems like over-reaching, or makes a user uncomfortable?
>
> How transparent is an app about its third party collaborators?
>
> Are there any recent (reputable) press release, indicating that an app is doing a poor job of safe-guarding user data?

As the next step, we wholeheartedly second the recommendation to the users made in [37] to regularly audit privacy settings of those femtech apps that they already have installed, and are using. As indicated in our study of femtech apps’ privacy policies, some of the apps have undergone significant privacy changes in recent years. While those changes are reflected in the apps’ policies, once again, the onus is on a user to make sure that those changes are reflected in that app’s privacy settings as well, and that an app is not over-reaching.

Additionally, we would like to point out that with recent regulatory frameworks, such as CCPA [16] and GDPR [29], users could and should feel more empowered, and more in control of their data. That may include occasionally asking the app developer what data about a user they hold, how and who is using it, as well as simply asking the app developer to remove the data held about a particular user.

Lastly, while we believe the actions that we have enumerated in this section are beneficial to users, we also recognize the burden that is placed on individual users who are asked to make these considerations for each app that they use. Similarly, we recognize that not all of the femtech data issues are remedied by users being vigilant. As we discussed previously, several group privacy risks are less a result of any one individual’s behavior and instead are impacted by user behavior in the aggregate. These concerns must be addressed by app developers and, perhaps most crucially, regulators. Nonetheless, given the limitations to current regulations, we emphatically encourage users to still consider the recommendations that we have made in this section.

### 7.2. Recommendations for App Developers

When reporting our experimental results, we made a decision to not disclose apps names, because we strongly believe that the observed problems with apps are caused by omission, and not by malice. Moreover, many of the observed problems are relatively straightforward to address, and we put our trust that most of the developers are going to do the right thing.

Doing the right thing when storing and transferring femtech data is, however, only a necessary condition. Once again, we wholeheartedly support recommendations made in [37] that app developers should invest a conscious effort to limit the data they collected, and how and with whom they share it.

### 7.3. Recommendations for Regulators

While regulatory frameworks such as CCPA [16] and GDPR [29] do a great job of empowering users and recognizing the importance of data collected about users and user privacy, these frameworks themselves may not be enough.

When it comes to femtech data, one possible approach might be to treat femtech data as another instance of HIPAA-protected data [40]. Doing so would open some rather challenging practical issues, but combined with the existing privacy frameworks, it would likely provide an additional layer of protection to femtech data. As noted in Rosas [64], HIPAA provides certain safeguards that would give users more control over their personal health information (PHI), when a company is considered a covered entity: “HIPAA’s Privacy Rule, Security Rule, and Breach Notification Rule outline parameters for PHI disclosure and safeguards that a covered entity must implement, establish patient rights pertaining to their PHI records, and provide notice requirements for breaches of PHI.” Already, Glow is itself considered a covered entity and it attests to being HIPAA compliant, so there is precedent for some of these protections being provided for femtech related applications.

Additionally, a possible approach might be to treat femtech systems as medical systems, and to accordingly apply a compliance requirement with standards such as International standard IEC 62304 [39] to them.

## VIII. Conclusion

In this paper, we analyze **femtech**, an umbrella name for software, diagnostics, products and services that use technology to track, analyze and improve women’s sexual wellness and reproductive health.

While acknowledging the possible benefits such technology may bring to those who have been neglected and marginalized in this space, we focus on femtech apps, and the observable risks that come with their adoption. In particular, we focus on data collected by femtech apps, which we refer to as **femtech data**. We identify and analyze possible negative implications of collecting, sharing and analyzing such data, and recognize four major groups of possible negative implications: (i) intrusion into sensitive personal health details, (ii) possible healthcare pricing discrimination, (iii) workplace discrimination, and (iv) abusive relationship dynamics.

We next conduct an experimental analysis, to understand who femtech data are shared with, which aspects of femtech data are being shared, and how data are being transmitted. Our analysis reveals unsurprising, but concerning results that some of the most intimate data a person can reveal about themselves are shared with multiple data aggregators, often verbatim as entered into an app by a user.

More concerning still, even after multiple reports highlighting related problems with health data, some of the widely popular femtech apps seem to be sharing data rather freely, without any attempt to anonymize, aggregate or obscure it. Adding insult to injury, we found several femtech apps that seem to encrypt the data that they share with data aggregators, but at the same time send that same data in plaintext to their own servers.

We choose to highlight our findings without pointing fingers at the developers because we strongly believe that the identified issues don’t stem from malice, but rather from lack of understanding of the problem. More importantly, we believe that some of the identified technical deficiencies can be fixed in future versions of the apps, and we encourage the developers to make these fixes.

The aim of our paper is, however, broader. We are concerned with the phenomenon of inverse privacy, and the impact that femtech data could have. We therefore aim to open a broader conversation among technologists, medical and legal experts, and privacy advocates, to better understand the best ways of collecting, sharing and analyzing femtech data.

## IX. Acknowledgement

We are grateful to Mr. Alexander Matsuoka who initiated the first version of this project. We thank the attendees of the USENIX HotSec 2019 Symposium for their thoughtful questions, comments and advices, related to a part of this project.

| Mobile App | Third Party | | | | | | | | | | |
|---|---|---|---|---|---|---|---|---|---|---|---|
| | **Targeted Marketing and Analytics** | | | | | | **Default Health Apps and Social Media** | | | | **Host** |
| | **AppsFlyer** | **Amplitude** | **Firebase** | **Adjust** | **FB Audiences / Analytics** | **Google Ads / Analytics** | **Apple HealthKit** | **Google Fit** | **FB** | **Twitter** | **AWS** |
| Pinkbird* | | | | | | | | | | | |
| Glow | | | | | | ✓ | ✓ | ✓ | | ✓ | |
| Ovia | | | | | | | ✓ | | ✓ | ✓ | |
| Mia | ✓ | ✓ | ✓ | | ✓ | | ✓ | ✓ | ✓ | | ✓ |
| Maya | | | | | | | | | | | |
| My Calendar | | | ✓ | | ✓ | ✓ | | | | ✓ | ✓ |
| Period Tracker* | | | | | | | | | | | |
| Clue | | ✓ | | ✓ | ✓ | ✓ | | ✓ | ✓ | | |
| Flo | ✓ | | | | ✓ | | ✓ | ✓ | | | |
| Period Calendar* | | | | | | | | | | | |
| Apple | | | | | | | ✓ | | | | |

*Figure 3: Third parties discussed within privacy policies of femtech mobile applications. Data is shared with third parties for targeted marketing and analytics, or pulled from third parties, by default, through some implicit consent from the user.*